\documentclass[twocolumn]{aastex701}
\usepackage{xcolor,array}

\shorttitle{SPHEREx background atlas of the RGPS footprint}
\shortauthors{Lim et al.}

\begin{document}

\title{A SPHEREx Spectral Background Atlas of the Roman Galactic Plane Survey Footprint}

\correspondingauthor{Wanggi Lim}

\author[0000-0003-4243-6809]{Wanggi Lim}
\affiliation{IPAC, California Institute of Technology, 1200 East California Boulevard, Pasadena, CA 91125, USA}
\email[show]{wlim@ipac.caltech.edu}

\author[0000-0002-3470-2954]{Jae Hwan Kang}
\email{jkang7@caltech.edu}
\affiliation{Division of Physics, Mathematics and Astronomy, California Institute of Technology, Pasadena, CA 91125, USA}

\author[0000-0001-6505-0293]{Keunho Kim}
\email{keunho11@caltech.edu}
\affiliation{IPAC, California Institute of Technology, 1200 East California Boulevard, Pasadena, CA 91125, USA}

\begin{abstract}
We present a 100-channel atlas of the local infrared background from 0.75 to 5\,\micron\ across the 691\,deg$^2$ wide-field footprint of the Roman Galactic Plane Survey.
Using the SPHEREx Data Release~1 Spectral All-Sky Cube, we estimate the background in each channel with a 14\arcmin\ median filter and symmetric sigma clipping.
We provide the observed intensities and background estimates on a common Galactic grid as spectral cubes and single-channel mosaics.
At short wavelengths, the Galactic midplane is generally fainter than the combined reference strips located $1.2^\circ$--$2^\circ$ on either side of the fitted midplane.
The median midplane-to-reference intensity ratio rises above unity near 1.5\,\micron\ for the survey as a whole and near 2\,\micron\ toward the bulge.
At a fixed wavelength, moving the strips closer to the plane can reverse the sign of the contrast.
Thus, a field that closely matches the Galactic background at one wavelength may be a poor reference at another.
Our injection tests also show that when a cloud or nebula fills the filter window, the background estimate can include much of the absorption or emission from the source itself.
With the atlas, observers can compare the spectra of candidate reference fields across the available channels and assess how the choice of background affects measurements of cloud absorption and nebular emission.
\end{abstract}



\newcommand{\plotPanorama}{%
\begin{figure*}[!tp]
\centering
\includegraphics[width=\textwidth]{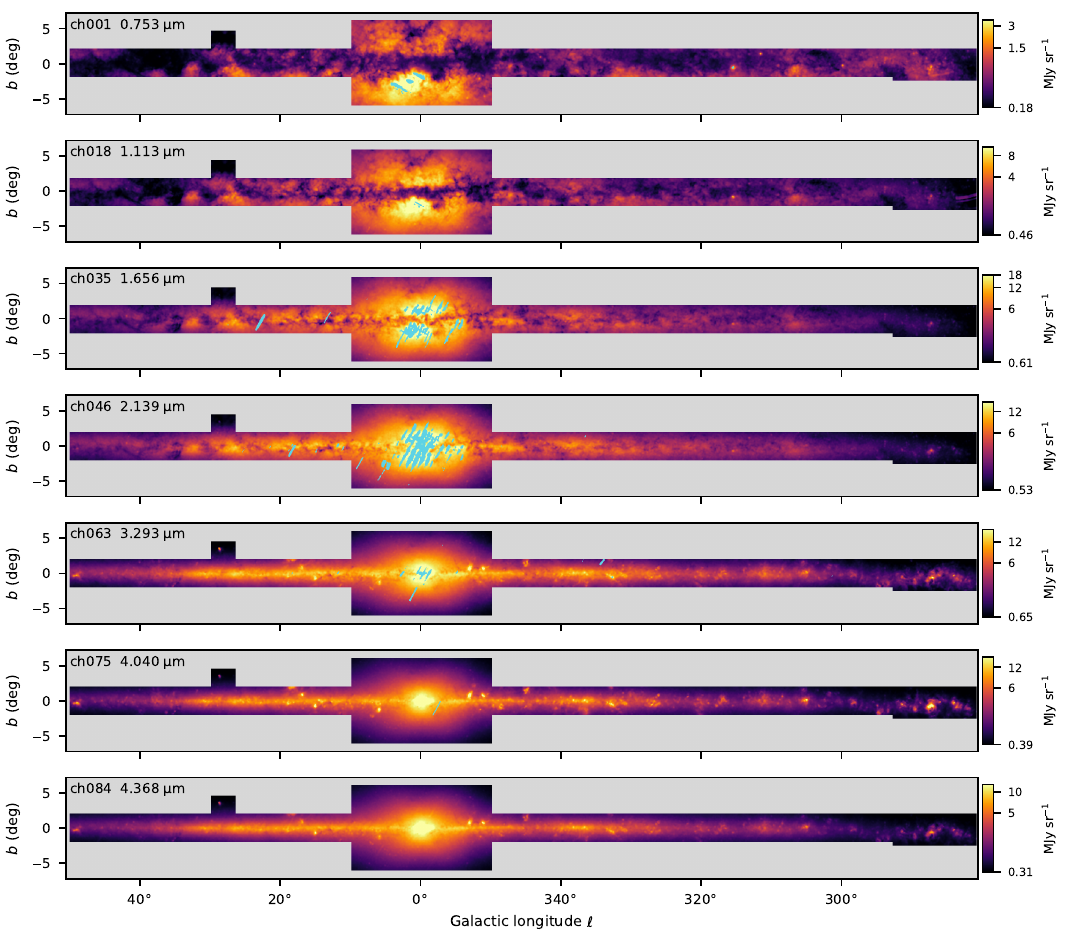}
\caption{\texttt{BACKGROUND} mosaics of the atlas at 0.753, 1.113, 1.656, 2.139, 3.293, 4.040 and 4.368\,\micron\
(channels 1, 18, 35, 46, 63, 75 and 84, from top to bottom). The channels containing the 3.3\,\micron\ PAH feature and Br$\alpha$ also include continuum emission. Mosaics are block-averaged by $8\times8$ pixels ($\approx$0.029$^\circ$). Each channel uses an
asinh stretch with limits at the 1st and 99.5th percentiles (MJy\,sr$^{-1}$). Each panel has its own color scale. Light gray: outside
the footprint; cyan: inside the requested footprint without a finite background value (missing-data stripes and unsupported background
nodes, prominent in the bulge at 1.66 and 2.14\,\micron). Longitude increases to the left.\label{fig:panorama}}
\end{figure*}%
}

\newcommand{\plotContrast}{%
\begin{figure}[!htbp]
\centering
\includegraphics[width=\columnwidth]{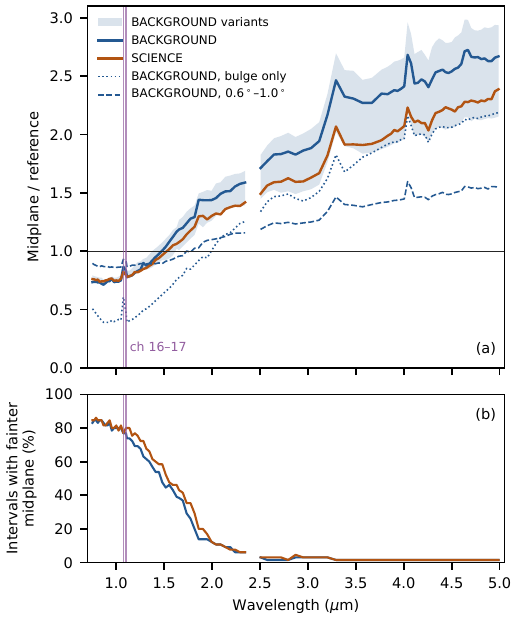}
\caption{(a) Median midplane-to-reference intensity ratio over $2^\circ$ longitude intervals. Solid blue and orange curves show the estimated background and input intensity, respectively. We compare $|b-b_0|<0.3^\circ$ with $1.2^\circ<|b-b_0|<2^\circ$ using finite samples in each map. The blue band spans the minimum and maximum background ratios at each wavelength for the adopted measurement and five alternatives. These change the reference intervals ($1.0^\circ$--$1.5^\circ$ or $1.5^\circ$--$2.0^\circ$), fix $b_0=0$, restrict $|b|\leq2^\circ$, or exclude the bulge. Dotted and dashed curves show the bulge alone ($|\ell|<10^\circ$) and a reference at $0.6^\circ$--$1.0^\circ$, respectively. Purple lines mark channels 16--17. Channels 51--52 are blank. (b) Percentage of usable intervals with a fainter midplane. There are 65 intervals except for 64 in the channel 34 background.\label{fig:contrast}}
\end{figure}%
}

\newcommand{\plotInjection}{%
\begin{figure*}[!tp]
\centering
\includegraphics[width=\textwidth]{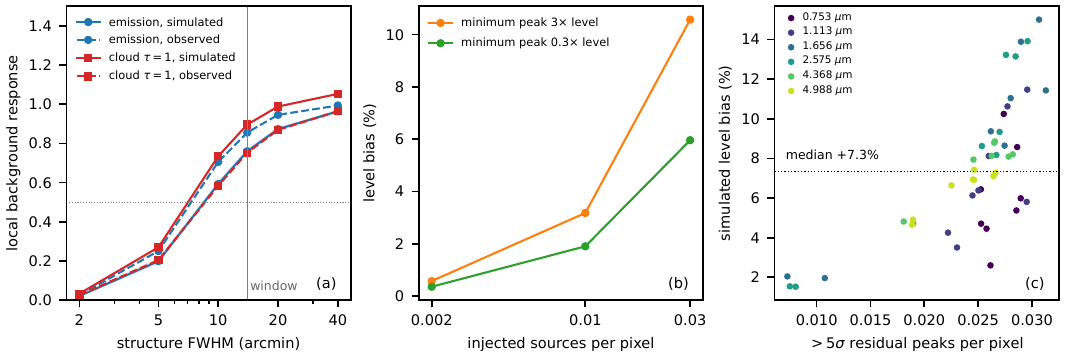}
\caption{Injection--recovery for the released estimator, 8 tiles $\times$ 6 channels. (a) Median of the local ratios of background change to injected emission or model diffuse decrement inside the half-maximum contour (Section~\ref{sec:inject}). Circles show Gaussian emission and squares show clouds of central optical depth unity. Solid and dashed lines show simulations and observed fields. Shading encloses the 16th--84th percentiles for simulated emission. The vertical line marks the 14\arcmin\ window. (b) Median fractional increase in the simulated background for two point-source populations with minimum peak intensities of 0.3 and 3 times the tile median background. (c) Fractional bias relative to the known diffuse intensity versus the density of residual peaks above $5\sigma$ in the observations. Colors indicate wavelength and the dotted line marks the median bias.\label{fig:inject}}
\end{figure*}%
}

\newcommand{\plotDirbe}{%
\begin{figure*}[!tp]
\centering
\includegraphics[width=\textwidth]{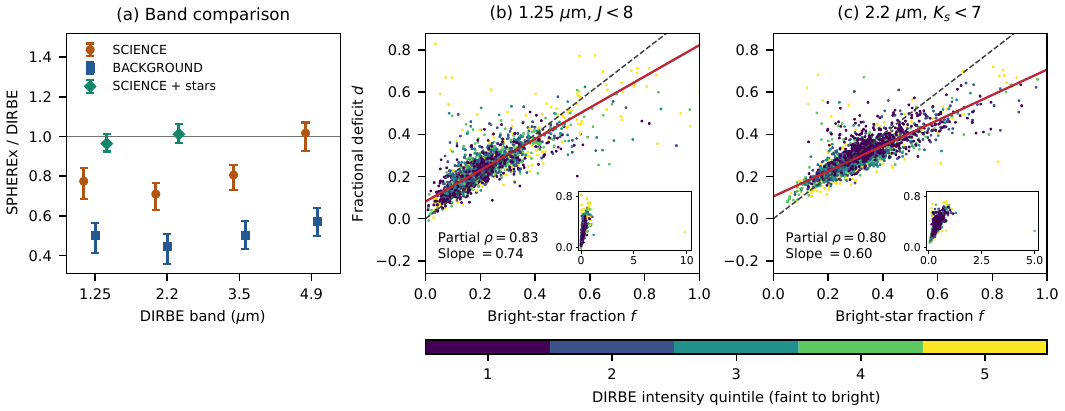}
\caption{Comparison with COBE/DIRBE for 2682 sightlines. (a) Median ratios to DIRBE for the input maps, local backgrounds, and input maps with the selected 2MASS stellar intensities added. Bars span the 16th--84th percentiles. SPHEREx samples 64\% of the response at 4.9\,\micron. (b,c) Fractional deficit $d=(I_{\rm DIRBE}-I_{\rm SCIENCE})/I_{\rm DIRBE}$ versus $f=I_{\rm stars}/I_{\rm DIRBE}$ in $0.7^\circ$ boxes. Colors indicate quintiles of DIRBE intensity within each band. Insets show the full range, including five and six sightlines with $f>1$, respectively. Red lines show Theil--Sen fits to all sightlines with intercepts given by the median of $d-bf$ for slope $b$. The dashed line $d=f$ represents the deficit expected if all selected stellar flux were missing and the remaining intensities agreed. Partial Spearman coefficients control for DIRBE intensity.\label{fig:dirbe}}
\end{figure*}%
}
\section{Introduction} \label{sec:intro}

The infrared sky toward the Galactic plane is shaped by the distribution of stars, extinction and scattering by dust, and emission from the interstellar medium \citep{Freudenreich1998,Arai2015,Tsumura2013}. Since the relative contributions of these components vary with both Galactic position and wavelength, a nearby field that closely matches the background toward a cloud or nebula in one band may be a poor reference in another.

COBE/DIRBE observations traced the large-scale distribution of near-infrared light across the Milky Way \citep{Boggess1992,Hauser1998}. At finer angular resolution, the Spitzer Galactic Legacy Infrared Mid-Plane Survey Extraordinaire (GLIMPSE) revealed the structure of the interstellar medium along the inner Galactic plane \citep{Benjamin2003,Churchwell2009}. Although these surveys cover large areas, the broadband intensities give us only a few samples of the spectrum, often with contributions from both line and continuum emission. The Spectro-Photometer for the History of the Universe, Epoch of Reionization and Ices Explorer (SPHEREx; \citealt{Bock2026}) now allows us to follow the spectrum at each position from 0.75 to 5\,\micron. For example, \citet{Murgia2026} traced the 3.3\,\micron\ polycyclic aromatic hydrocarbon (PAH) feature and Br$\alpha$ across the plane, while \citet{Hora2026} mapped ice absorption and PAH emission in individual regions.

For a cloud seen in absorption, the quantity of interest is the spectrum we would have observed along the same line of sight in the absence of the cloud. We generally have to estimate this spectrum from the surrounding emission. In their search for infrared dark clouds in Midcourse Space Experiment (MSX) 8.3\,\micron\ images, \citet{Simon2006} adopted a circular median filter of radius 15\arcmin. At 8\,\micron, \citet{Peretto2009} used a Gaussian with a full width at half maximum (FWHM) of $308''$ to identify dark clouds, and \citet{Watkins2025} used a 4.8\arcmin\ median filter to measure the fraction of a cloud seen in emission.

The choice of a smoothing scale depends in part on the angular extent of the cloud. A small window follows the absorption within an extended cloud, whereas a large window smooths over variations in the surrounding emission. When the cloud boundary is known, one can exclude the cloud from the background estimate. \citet{Butler2009} compared a square large median filter (LMF) 13\arcmin\ on a side with a small median filter (SMF) applied outside an ellipse enclosing each cloud. In the latter approach, the filtered intensities are interpolated across the ellipse \citep{Butler2009,Butler2012}.

Outside the masked cloud, the amplitude of spatial fluctuations in the background intensity can vary with wavelength. For example, \citet{LimTan2014} used a 4\arcmin\ SMF toward G028.37+00.07. In three adjacent control fields, the mean fractional dispersion after foreground subtraction increased from 17\% at 8\,\micron\ to 42\% at 70\,\micron.

For clouds seen in thermal emission, a fit to the Galactic latitude profile offers another way to separate the cloud from unrelated dust emission. \citet{Battersby2011} fitted Gaussians in latitude at successive longitudes to model Galactic cirrus in Herschel images. Comparing this approach with interpolation from outside the cloud, \citet{Lim2016} found that both yielded approximately lognormal mass surface density distributions, but the SMF shifted the peak to a 25\% lower surface density.

For spectroscopic measurements of extinction, even a modest difference between background estimates can have a large effect on the shape of the derived extinction curve. In a $2^\circ\times2^\circ$ SPHEREx pilot field at $\ell=300^\circ$, the median difference between a 14\arcmin\ LMF and a masked median was about 6\% across channels \citep{Lim2026pilot}. For an infrared dark cloud in the pilot field, the two background estimates yielded normalized optical-depth proxies that differed by order unity at 3--5\,\micron. To extend this work beyond a single field, we need to estimate the background on a common angular scale over a wide range of stellar densities and to determine how much of the structure associated with a cloud enters this estimate.

Here, we present a 100-channel atlas of the local infrared background derived from the SPHEREx Data Release~1 (DR1) Spectral All-Sky Cube \citep{SPHEREx_DR1_cube} over the 691\,deg$^2$ wide-field footprint of the Roman Galactic Plane Survey (RGPS) \citep{RGPS2025}. We retain the 14\arcmin\ LMF window of the pilot study so that we can compare the two reductions on the same angular scale. Since the LMF requires no prior knowledge of cloud boundaries, we can apply it throughout the disk and bulge to estimate the combined light from unresolved stars and diffuse emission. We use these maps to examine how the latitude profile of the Galactic light varies with wavelength. By adding sources of different angular sizes to the images, we also determine when the local estimate follows the emission or absorption of the source itself.

\section{Data and footprint} \label{sec:data}

\subsection{SPHEREx DR1 Spectral All-Sky Cube}
We use the \texttt{IMAGE} extension of the SPHEREx DR1 Spectral All-Sky Cube \citep{SPHEREx_DR1_cube}. The SPHEREx Science Data Center processes the individual spectral images \citep{Akeson2026}. The DR1 pipeline subtracts zodiacal light before coadding the images \citep[][Sections~2.5 and 3.4]{SPHERExExpSup}. Some other SPHEREx maps include additional corrections for striping or atmospheric emission \citep{Cukierman2026,SPHERExExpSup}.

The DR1 cubes are indexed by HEALPix \citep{Gorski2005} and contain 102 spectral planes from 0.75 to 5.0\,\micron. We retain the DR1 channel numbering, including the two blank planes at 2.40 and 2.45\,\micron\ (channels 51 and 52, detector:subchannel 3:17 and 4:1, respectively). SPHEREx has a nominal resolving power of $R\approx35$--130 \citep{Hui2026resp}. The resolving powers tabulated in DR1 span $R=34$--135. We give the DR1 wavelengths, bandpasses, and resolving powers in the \texttt{SPECTRAL\_CHANNELS} table of each tile.

We use pixels with finite \texttt{IMAGE} values and \texttt{NHITS}\,$>0$, with no additional cuts on \texttt{FLAGS} (\texttt{REJBITS}\,=\,0). The hit count indicates coverage and does not enter the average as an inverse variance. Each tile's \texttt{INPUTS} table identifies the DR1 cubes from the November 2026 public release \citep{SPHERExDR1overview}. We use the HiPS order-5 build \texttt{hips\_20261026} with \texttt{VERSION}\,=\,7.2.0 and \texttt{ORIGIN}\,=\,SSDC in the input headers.

\begin{table*}[t]
\centering
\caption{Atlas release v1.0.0: data products and quality flags \label{tab:products}}
\footnotesize
\setlength{\tabcolsep}{3pt}
\renewcommand{\arraystretch}{1.14}
\begin{tabular}{>{\raggedright\arraybackslash}p{3.3cm}>{\raggedright\arraybackslash}p{6.0cm}>{\raggedright\arraybackslash}p{7.0cm}}
\hline
{Item} & {Content} & {Notes} \\
\hline

\multicolumn{3}{l}{\emph{FITS files} (439; 275\,GB; CC~BY~4.0)} \\
Tile cubes (339) & \texttt{SCIENCE}, \texttt{BACKGROUND}, \texttt{RESIDUAL}, \texttt{SUPPORT} & $504\times504\times102$, float32, MJy\,sr$^{-1}$ (\texttt{SUPPORT}: fraction) \\
 & \texttt{QUALITY} & $504\times504\times102$, int16 bit mask \\
 & \texttt{REGION\_MASK} & $504\times504$, uint8, requested footprint \\
 & \texttt{SPECTRAL\_CHANNELS}, \texttt{WCS-WAVE}, \texttt{INPUTS} & channel table, \texttt{WAVE-TAB}, DR1 input list \\
Mosaics (100) & \texttt{SCIENCE}, \texttt{BACKGROUND} & $36288\times4032$, $12\farcs9$, Galactic CAR; one per non-blank channel; no \texttt{QUALITY}/\texttt{SUPPORT}; NaN outside footprint \\
\hline
\multicolumn{3}{l}{\emph{\texttt{QUALITY} bits}} \\
1 & outside requested footprint & \\
2 & no \texttt{SCIENCE} support & \texttt{SCIENCE} NaN \\
4 & low neighborhood support & \texttt{SUPPORT}$<0.8$ in populated channels \\
8 & no background solution & \texttt{BACKGROUND} NaN, irrespective of footprint membership \\
16 & blank DR1 plane & channels 51 and 52 have zero \texttt{SUPPORT} with flag 4 unset \\
32 & unprocessed diagnostic plane & \\
\hline
\end{tabular}
\par\smallskip\begin{minipage}{0.96\textwidth}\footnotesize
Select pixels with \texttt{REGION\_MASK}=1 before applying quality cuts. The tile flags omit the additive excess in channels 16--17 and the candidate discontinuity in channel 61 near the Galactic center (Sections~\ref{sec:hei} and \ref{sec:seams}). No per-pixel uncertainty is supplied.
\end{minipage}
\end{table*}
\subsection{Footprint}
We adopt the 691\,deg$^2$ wide-field footprint of the Roman Galactic Plane Survey \citep[Section~3.1 and Figure~4.1]{RGPS2025}. The survey design sets the spatial limits only. All intensities come from SPHEREx.

The disk region covers $-67^\circ<\ell<+50.1^\circ$ at $|b|<2^\circ$. The footprint extends to Carina ($-79^\circ<\ell<-67^\circ$, $-2.5^\circ<b<2^\circ$). At higher latitudes, the footprint includes the bulge ($|\ell|<10^\circ$, $2^\circ<|b|<6^\circ$) and Serpens South ($26.5^\circ<\ell<30^\circ$, $2^\circ<b<4.5^\circ$).

We divide the area into 339 nonoverlapping tiles on a common Galactic plate carr\'ee (CAR) grid. Each tile contains $504\times504$ pixels of $12\farcs9$ and spans $1.806^\circ$ on a side. Near the latitude limits, only a small fraction of a tile may lie within the footprint. The \texttt{REGION\_MASK} in each tile identifies the pixels inside the union of the survey regions. These pixels cover 690.9\,deg$^2$.

\plotPanorama
\section{Methods} \label{sec:methods}

\subsection{Reprojection}
We construct the spectra on the common tile grid from 528 HEALPix order-5 cubes, each with $512\times512$ pixels of $\approx14''$. For each channel, we reproject the images by bilinear interpolation (\texttt{reproject\_interp}) and average their intensities with equal weight where they overlap. The resulting \texttt{SCIENCE} cube gives the surface brightness in MJy\,sr$^{-1}$.
Bilinear resampling broadens the $13\farcs98$ native pixel response to an effective FWHM of $\approx18\arcsec$ in one dimension, excluding the point-spread function (PSF). This scale is small compared with the 14\arcmin\ background window.

\subsection{Background estimator} \label{sec:estimator}
To limit the contribution of bright sources to the LMF, \citet{Butler2009} and \citet{Lim2026pilot} rejected intensities above twice the local mode. In an earlier DR1 reduction, we estimated the mode from a 100-bin histogram. As the window moved across a bright field, a change in the modal bin could shift the rejection threshold abruptly and produce a step in the background. We therefore clip symmetrically about the median, which requires no binning.

We use the same 14\arcmin\ window in all channels and vary the source size in the injection tests (Section~\ref{sec:inject}). To apply the filter across tile boundaries, we evaluate the background on a common grid of nodes spaced by 3 pixels ($38\farcs7$) along each axis. The nodes fall at tile pixels $1+3k$ with zero-based indexing. Since $504=3\times168$, the spacing and phase are continuous across adjacent tiles.

At each node, we center a $65\times65$ pixel window (14\arcmin). Near a tile edge, we use a 36-pixel border from the neighboring \texttt{SCIENCE} images. Where a neighboring tile is absent, we reproject the border directly from DR1. We test for residual discontinuities in Section~\ref{sec:seams}.

We leave a node undefined if less than 80\% of its window has finite \texttt{SCIENCE} values. Only positive, finite intensities enter the background estimate. Nonpositive values account for at most 0.04\% of the finite pixels in 18 tile--channel samples ($3.6\times10^6$ pixels). At each iteration, we reject intensities that differ from the median by $3\sigma$ or more, where $\sigma$ is 1.4826 times the median absolute deviation (MAD). Clipping stops when no samples are rejected, the MAD vanishes, or five iterations are complete. The node value is the median of the surviving intensities and is undefined if fewer than 50 remain.

We interpolate the node values bilinearly to the pixel grid (\texttt{RegularGridInterpolator}, linear). At each pixel, \texttt{SUPPORT} gives the finite fraction of the window centered there. We set \texttt{BACKGROUND} to NaN if \texttt{SCIENCE} is NaN, if \texttt{SUPPORT}\,$<0.8$, or if any of the four surrounding nodes is undefined. Subtracting \texttt{BACKGROUND} from \texttt{SCIENCE} gives \texttt{RESIDUAL}.

\subsection{Products and quality flags}
The 339 tile cubes (Table~\ref{tab:products}) give the input, background, and residual spectra at each position, together with the support and quality flags. We use the 100 single-channel mosaics to trace the latitude profiles of the input and background intensities across tile boundaries. All 439 FITS files (275\,GB) pass FITS checksum verification.
The primary headers record the processing hash (\texttt{RUNHASH}), product version (\texttt{PRODVER}) and license (CC~BY~4.0).

\section{The atlas} \label{sec:atlas}

\subsection{The Galactic plane across seven channels}
At 0.75\,\micron, dark lanes extend for several degrees along the Galactic midplane (Figure~\ref{fig:panorama}). Toward the Galactic center, the bulge is particularly prominent on either side of these lanes. By 4.37\,\micron, the brightest emission lies close to the midplane itself. We also see extended nebulae in the background maps, especially in the channels containing the 3.3\,\micron\ PAH feature and Br$\alpha$.

\subsection{Reversal of the midplane contrast} \label{sec:contrast}
\plotContrast
At 0.75\,\micron, the midplane is fainter than the reference strips above and below it in 83\% of the longitude intervals. At 4.37\,\micron, this fraction drops to 2\% (Figure~\ref{fig:contrast}).

To quantify this change, we divide the survey into 65 intervals of $2^\circ$ in longitude. In each interval, we fit a $\mathrm{sech}^2$ profile plus a linear baseline to the latitude distribution of the 4.368\,\micron\ background. We adopt the center of the fitted profile as the midplane latitude $b_0$. The median $b_0$ is $-0.09^\circ$.

We compare the intensity within $|b-b_0|<0.3^\circ$ with that in two reference strips at $1.2^\circ<|b-b_0|<2^\circ$. In each map, we average the finite intensities in $24\times24$ pixel blocks ($5.16\arcmin$ on a side) and divide the median block intensity in the midplane by that in the reference strips. We require at least five valid blocks in each region. All longitude intervals meet this criterion except one in the channel 34 background.

The median midplane-to-reference ratio in the background maps increases from 0.73 at 0.75\,\micron\ to 0.88 at 1.32\,\micron\ and 2.54 at 4.37\,\micron. We find much the same trend in the input images, with ratios of 0.76, 0.86, and 2.20, respectively. At 0.75\,\micron, replacing the mean intensity within each block with the median gives ratios of 0.74 in the background and 0.72 in the input. We exclude channels 16--17 from the physical interpretation (Section~\ref{sec:hei}).

At 1.66\,\micron, the midplane is still relatively faint toward the bulge but is brighter than the reference strips over much of the rest of the survey. The median background ratio is 0.77 for intervals centered at $|\ell|<10^\circ$ and 1.27 elsewhere. The corresponding input ratios are 0.74 and 1.17. Linear interpolation between channels gives equal midplane and reference intensities near 1.99\,\micron\ toward the bulge in both maps. Across the survey, this occurs at 1.48\,\micron\ in the background and 1.53\,\micron\ in the input.

To examine the effect of incomplete coverage toward the bulge, we used only pixels common to both maps in each of the 24 channels from 1.284 to 2.189\,\micron. The bulge ratio then reaches unity at 1.99\,\micron\ in the background and 2.02\,\micron\ in the input. Requiring at least 80\% common coverage per block at all these wavelengths leaves eight of the ten bulge intervals. The reversal still occurs at longer wavelengths toward the bulge (1.87 and 2.00\,\micron) than across the survey (1.48 and 1.54\,\micron). Both maps share the input data and the adopted $b_0$.

The choice of reference latitude can itself reverse the contrast. At 1.66\,\micron, moving the reference strips inward to $0.6^\circ$--$1.0^\circ$ changes the survey-wide background ratio from 1.19 to 0.96. With the nearer strips, the ratio crosses unity three times between 1.73 and 1.79\,\micron. Apart from the bulge-only measurement, the other choices in Figure~\ref{fig:contrast}a give crossings at about 1.4--1.6\,\micron\ in the background and 1.5--1.7\,\micron\ in the input.

\subsection{Coverage}
For each tile and channel, we measure the fraction of pixels within the footprint that have a finite \texttt{BACKGROUND}. Over the 100 non-blank channels, the median coverage is 0.996 (mean 0.980). It falls to 0.985 in channels 60--66 near 3.0--3.4\,\micron\ and to 0.951 in channel 16, where 251 of 339 tiles have coverage below 0.99.

At $\ell\approx0^\circ$, gaps in the DR1 data follow the scan pattern at a position angle of $\approx150^\circ$ (Figure~\ref{fig:panorama}). They broaden in \texttt{BACKGROUND} wherever less than 80\% of the filter window has valid data. In channel 17, the median coverage is 0.994, yet 54 tiles have coverage below 0.8, of which 50 are centered at $|\ell|<12^\circ$. In two tiles at $b\approx-2.7^\circ$ and $\ell\approx1^\circ$--$3^\circ$ (\texttt{g-0001\_-0002} and \texttt{g-0002\_-0002}), we find no finite background values in channel 16 and less than 0.1\% coverage in channel 17.

\section{Validation} \label{sec:validation}

\subsection{Injection and recovery} \label{sec:inject}
\plotInjection
To measure how much extended emission and absorption enter the background estimate, we added model nebulae and clouds to eight observed tiles at six wavelengths each (Figure~\ref{fig:inject}a and Appendix~\ref{app:inject}). For each image, we also simulated a field with a 30\% linear gradient across the tile about its median background, noise matched to the observation, and point sources drawn from residual peaks above $5\sigma$.

We adopt a Gaussian profile $g$ of unit peak and FWHM 2, 5, 10, 14, 20 or 40\arcmin. For emission, we add $Lg$ to the image, where $L$ is the median background intensity of the tile. For absorption, we take $g$ to be the optical depth of a cloud and multiply the entire image by $\exp(-g)$, with no separate foreground component.

Within the half-maximum contour ($g\geq0.5$), we divide the change in background by the local change in diffuse intensity. For emission, the latter is known ($Lg$) in both cases. For absorption, we use $D[\exp(-g)-1]$, where $D$ is the known diffuse intensity in the simulation or the pre-injection background estimate in the observed field. Crowding can thus affect the denominator for absorption in the observations. We sample every third interior node along each axis and take the median over nodes and then over valid tile--channel pairs.

For emission, the response increases from 0.02 at $2\arcmin$ to 0.87 at $20\arcmin$ in the simulations and from 0.03 to 0.95 in the observed fields. By linear interpolation between the 5\arcmin\ and 10\arcmin\ measurements, we find a response of 0.5 at 8.8\arcmin\ and 7.7\arcmin, respectively. At the width of the filter window (14\arcmin), the response to emission is larger in the observed fields than in the simulations (0.86 versus 0.76), whereas the reverse holds for absorption (0.75 versus 0.90). For a uniform additive offset, the responses in the simulations and observed fields are 0.99 and 1.00, respectively.

To isolate the effect of crowding (Figure~\ref{fig:inject}b), we added randomly positioned Gaussian point sources of dispersion 0.7 pixel. We drew peak intensities $A$ from $dN/dA\propto A^{-2}$ between $A_{\min}$ and $10^3 A_{\min}$. At source densities of 0.002 and 0.03 per pixel, the median increases in background were 0.6\% and 10.6\% for $A_{\min}=3L$, and 0.4\% and 6.0\% for $A_{\min}=0.3L$.

The median fractional excess of the estimated background over the known diffuse intensity ranges from 1.5\% to 15\% across the 48 simulated tile--channel pairs, with a median of 7.3\% across pairs (Figure~\ref{fig:inject}c). The excess tends to be larger in fields with a higher density of residual peaks above $5\sigma$ in the observations (Spearman $\rho=0.76$). For individual channels (eight tiles each), $\rho$ ranges from 0.31 to 0.93. Since we draw the simulated point sources from these same observations, the median excess is specific to the adopted source populations and cannot be applied as a correction over the whole survey.

Two of the eight tiles have centers outside the requested footprint. Restricting the analysis to the other six gives a median simulated bias of 6.8\% and half-response widths for emission of 8.8\arcmin\ in simulations and 7.8\arcmin\ in observed fields.

\subsection{Effect of the clipping threshold} \label{sec:steps}
Symmetric clipping greatly reduces the frequency of abrupt changes in the background. We flag a jump between adjacent nodes if the absolute intensity difference exceeds both six times the median absolute difference in a $9\times9$-node neighborhood and 0.1\% of the median background in the earlier reduction. Of 833,851,406 node pairs with finite values in both reductions, 33,743,509 (4.05\%) meet these criteria with the mode-based cutoff and 704,581 (0.0845\%) with symmetric clipping, a relative reduction of 97.9\%.

The fraction decreases in every channel when pooled over tiles. Of the 33,900 tile--channel planes, 33,844 have fewer flagged pairs, 25 show no change, 25 have more, and six have no eligible pairs. For each tile and channel, we also normalize the 99th percentile of the absolute differences by the earlier median background. The median normalized jump falls from 6.42\% to 2.25\% on the same finite support.

\subsection{Tile boundaries} \label{sec:seams}
Large differences in intensity are about as frequent across tile boundaries as within tiles. We flag a boundary if the 90th percentile of the absolute pixel-to-pixel differences across it exceeds twice that pooled over parallel cuts 4 and 8 pixels to either side. We require at least 32 positions with valid differences along the boundary and all four cuts. Across 597 distinct boundaries in 28 channels, we flag 125 of 16,604 eligible boundary--channel pairs (0.75\%). For cuts through tile centers at the same phase of the node grid, we flag 298 of 28,816 pairs (1.03\%).

To test our sensitivity to sharp steps, we injected them at the interior cuts in all 339 tiles in 12 channels. We detected 45\%, 89\% and 99\% of steps of 0.5, 1 and 2\% of the local background, respectively, and flagged 0.9\% of cuts with no step.

In channel 61, the boundary between \texttt{g+0000\_-0001} and \texttt{g+0000\_+0000} near the Galactic center has a much larger ratio than any interior cut in this channel. We identify this boundary in the release. Its origin remains uncertain.

\subsection{An additive excess in channels 16--17} \label{sec:hei}
In channels 16 and 17, we see stripes of excess emission aligned with the exposure footprints. The excess is present in both \texttt{SCIENCE} and \texttt{BACKGROUND}. To examine its dependence on the brightness of the field, we selected every eighth tile in filename order starting with the first. Most of the resulting 43 tiles lie at $b\approx+0.9^\circ$. In each tile, we used pixels with finite \texttt{SCIENCE} and \texttt{QUALITY}=0 in channels 15--18, excluding the brightest 5\% in channel 18.

Least-squares fits of the intensities in channels 15, 16 and 17 against channel 18 give median intercepts of $-0.012$, $+0.93$ and $+0.33$\,MJy\,sr$^{-1}$, respectively. In channel 16, where the excess is largest, we estimated the continuum by linear interpolation in wavelength between channels 15 and 18. The excess depends very little on the continuum intensity, with a median slope of $-0.002$. This nearly additive contribution and its wavelength are consistent with the terrestrial \ion{He}{1} 1.083\,\micron\ emission reported in SPHEREx data \citep{Hui2026He}. We recommend flagging channels 16--17 in studies of diffuse emission.

\subsection{Comparison with the pilot} \label{sec:pilot}
In the $2^\circ\times2^\circ$ field at $\ell=300^\circ$, the DR1 background is 8.8\% brighter than that derived by \citet{Lim2026pilot}. To investigate this difference, we applied the atlas estimator to the pilot images before and after bilinear resampling to the DR1 grid (Table~\ref{tab:pilot}).

\begin{table}[!htbp]
\centering
\caption{Background comparisons in the pilot field\label{tab:pilot}}
\footnotesize
\setlength{\tabcolsep}{3pt}
\renewcommand{\arraystretch}{1.13}
\begin{tabular}{llcr}
\hline
Comparison & Change & Median ratio & $\Delta$ (\%) \\
\hline
$N/P$ & Estimator at $6\farcs15$ & $0.900\pm0.024$ & $-10.0$ \\
$R/N$ & Resampling before filtering & $1.074\pm0.038$ & $+7.4$ \\
$R/P$ & Estimator and sampling & $0.963\pm0.010$ & $-3.7$ \\
$D/R$ & Input at $12\farcs9$ & $1.121\pm0.073$ & $+12.1$ \\
$D/P$ & All changes & $1.088\pm0.075$ & $+8.8$ \\
\hline
\end{tabular}
\par\smallskip
\begin{minipage}{0.98\columnwidth}\footnotesize
$P$ denotes the published pilot map with an upper cut at twice the local mode. $N$ and $R$ use symmetric $3\sigma$ clipping on the native ($6\farcs15$) and resampled ($12\farcs9$) pilot images, respectively. $D$ is the released DR1 map. All use a nominal 14\arcmin\ window. Values give the median and $1.4826\,\mathrm{MAD}$ across 100 channels. $\Delta$ is the percentage change relative to the denominator. Each row is summarized independently.
\end{minipage}
\end{table}

We matched each DR1 channel to the nearest nominal pilot wavelength. The median absolute separation was 0.003\,\micron\ and the maximum was 0.011\,\micron. We compared all four maps on the $12\farcs9$ grid. For each channel, we took the median ratio of mean intensities in $10\times10$ pixel blocks with at least 80\% common finite coverage and positive means in all four maps.

\plotDirbe
Applying the atlas procedure at the native sampling lowers the pilot background by 10.0\%. Resampling before filtering partly offsets this decrease. The $R/N$ comparison also includes a change in node spacing from $36\farcs9$ to $38\farcs7$. With the estimator and sampling matched, the DR1 background is 12.1\% brighter than the reprocessed pilot background. We cannot separate the effects of calibration, coaddition, and sky coverage on this difference.

\subsection{Comparison with COBE/DIRBE} \label{sec:dirbe}
The SPHEREx input images are systematically fainter than the DIRBE maps in the three bands fully covered by SPHEREx (Figure~\ref{fig:dirbe}a). We compare \texttt{SCIENCE} with the DIRBE zodiacal-light-subtracted mission-average maps (Pass 3B, NASA LAMBDA) \citep{Hauser1998,Kelsall1998,DIRBEExpSup} at 2682 DIRBE positions within the footprint.

We interpolate the SPHEREx intensities linearly between channel centers, including across blank channels 51--52 in the 2.2\,\micron\ band, and weight them by the DIRBE band responses using the DIRBE $\nu I_\nu=\mathrm{const.}$ convention. At each position, we average over $196\times196$ mosaic pixels ($0.702^\circ$ on a side), centering the box on the nearest point of a grid spaced by 28 pixels. The median offset from the DIRBE position is $2.38\arcmin$ and the maximum is $4.23\arcmin$. We require more than 90\% finite coverage in both SPHEREx maps in each of the 87 populated channels from 14 to 102. Adjacent boxes overlap.

The median SPHEREx/DIRBE intensity ratios at 1.25, 2.2 and 3.5\,\micron\ are $0.77\pm0.07$, $0.71\pm0.06$ and $0.81\pm0.06$, respectively, where the quoted scatter is $1.4826\times\mathrm{MAD}$ across pixels. At 4.9\,\micron, SPHEREx covers only 64\% of the DIRBE response. The ratio of $1.02\pm0.06$ in this band refers to the integral renormalized over this limited wavelength range.

The SPHEREx deficit increases with the intensity of bright stars. As in earlier work at high Galactic latitudes \citep{Wright2001}, we use the Two Micron All Sky Survey (2MASS) to estimate the stellar contribution. We sum the flux densities from the 2MASS catalog \citep{Skrutskie2006,PSCdata} in each SPHEREx box and divide by its solid angle. We select finite magnitudes with $J<8$ and $K_s<7$ separately, adopting zero points of 1594 and 666.7~Jy \citep[Table~2]{Cohen2003} with no photometric quality cut or color correction. We have no corresponding stellar estimate at 3.5 or 4.9\,\micron.

At 1.25 and 2.2\,\micron, the Spearman correlations between the intensity deficit and the stellar intensity are 0.89 and 0.92, respectively. To compare fields of similar brightness, we normalize both quantities by the DIRBE intensity, obtaining the fractional deficit $d$ and stellar fraction $f$ (Figure~\ref{fig:dirbe}b,c). After removing the linear dependence of each rank on the rank of DIRBE intensity, we find partial correlations of 0.83 and 0.80. Within individual intensity quintiles, the correlations range from 0.74 to 0.86. The fractions share a denominator, and adjacent boxes can contain the same stars.

The median pairwise slopes of $d$ against $f$ \citep{Sen1968} are 0.74 and 0.60. Tightening both limits by one magnitude gives 0.74 and 0.59. The ordinary least-squares slopes are sensitive to a single star near a corner of the box for DIRBE pixel 329893. With $J=-1.45$ and $K_s=-2.01$, this star brings $f$ to 9.76 and 4.94 in the two bands. Omitting this sightline changes the least-squares slopes from 0.19 and 0.36 to 0.61 and 0.55. Restricting the sample to $f<1$ gives 0.64 and 0.57.

Unlike the DIRBE beam \citep{Levenson2007}, a square aperture gives full weight to stars near its edge. Moving only the stellar apertures to the DIRBE positions and adopting $0.700^\circ$ boxes excludes this star from that sightline. The least-squares slopes then become 0.62 and 0.55, while the median pairwise slopes change little (0.74 and 0.61).

Adding the catalog intensity raises the median SPHEREx/DIRBE ratios to 0.96 and 1.01 (Figure~\ref{fig:dirbe}a). Given the aperture dependence, uncertainties in bright-star photometry, and differences between the 2MASS and DIRBE passbands, neither these ratios nor the slopes determine the fraction of stellar light lost in coaddition.

In the native DR1 images, we find substantial gaps around bright stars. For eight stars with $2<K_s<3.5$ in four cubes, the median fractions of missing pixels within $20\arcsec$ are 89\% in channel 41 and 100\% in channel 61. For 18 fainter stars with $6.9<K_s<7$ in one of these cubes, we divide the mean \texttt{NHITS} within $20\arcsec$ by the median beyond $5\arcmin$ in an $81\times81$ pixel cutout. The median ratios are 0.73 and 0.75, respectively. These losses are consistent with the rejection of nonlinear, bloomed, persistent and halo pixels in DR1 \citep[][Sections~2.5 and 3.4]{SPHERExExpSup}.

Since the clipped median further suppresses bright sources, we expect a lower ratio for \texttt{BACKGROUND} than for \texttt{SCIENCE}. The median \texttt{BACKGROUND}/DIRBE ratios range from 0.44 to 0.57. We have no external check of the absolute background level on arcminute scales.

\subsection{\texttt{RESIDUAL} statistics}
In the residual images, unresolved sources and structured emission contribute to the wings of the intensity distribution. We selected every third tile in the sample of Section~\ref{sec:hei} starting with the first. For each of these 15 tiles in channels 1, 16, 31, 46, 61, 76, 91 and 102, we computed $\sigma=1.4826\,\mathrm{MAD}$ from finite residuals with \texttt{QUALITY}=0. For each channel, we take the median over tiles of the fraction of pixels with $|\texttt{RESIDUAL}|>3\sigma$ about zero. These median fractions range from 9.5\% to 14.8\%. This threshold has no simple Gaussian significance.
\section{Discussion} \label{sec:discussion}

\subsection{The infrared background toward the Galactic midplane}
The wavelength range over which the midplane is fainter than the reference strips extends farther into the infrared toward the bulge than toward the rest of the disk (Figure~\ref{fig:contrast}). We see this difference in the input images as well as in the background maps. One possible explanation is that much of the stellar light we observe toward the bulge originates behind a large column of dust. As the extinction decreases from $J$ to $K_s$ \citep{Nishiyama2009}, an increasing fraction of this light reaches us through the plane.

The extent to which extinction can account for the observed profiles depends on the relative distributions of stars and dust \citep{Freudenreich1998,Drimmel2001}. For example, red-clump stars show large variations in reddening across the bulge \citep{Gonzalez2012}, and the extinction builds up differently with distance along different lines of sight \citep{Marshall2006}. The background also includes diffuse light. At 0.95--1.65\,\micron, the spectrum measured with the Cosmic Infrared Background Experiment (CIBER) is consistent with scattered starlight \citep{Arai2015}, while at longer wavelengths, PAHs and ionized gas contribute to the emission \citep{Tsumura2013,Murgia2026}. Thus, the wavelength at which the midplane and the reference strips have equal intensities depends on which of these components we sample as we move away from the plane. We cannot infer an extinction law from this wavelength alone.

We have not fitted a stellar distribution or tested the latitude profiles against an extinction map in the present study. A useful test of models of the Galactic disk and bar \citep{Freudenreich1998} would be to compare the width and depth of the midplane depression as a function of longitude and wavelength. For example, two models giving the same midplane color can predict different gradients in surface brightness with $|b|$. One could use the stellar populations of \citet{Robin2003} or \citet{Girardi2005} to construct synthetic images, accounting for extinction and diffuse emission. Applying the same point-source selection and spatial filtering to these images would then allow a comparison with the full latitude profiles in the longitude intervals of Figure~\ref{fig:contrast}.

\subsection{Measuring extinction toward individual clouds}
While stellar color excesses probe the extinction along individual lines of sight \citep{Nidever2012}, absorption against extended emission can be measured even where few background stars are detected. The difficulty in this case is to determine how much of the observed light originates behind the cloud. For negligible emission and scattering by the cloud, the observed intensity is
\begin{equation}
 I_\lambda = I_{\lambda,\mathrm{fg}} + I_{\lambda,\mathrm{bg}}\exp(-\tau_\lambda),
 \label{eq:transfer}
\end{equation}
where $I_{\lambda,\mathrm{fg}}$ arises in front of the cloud and $I_{\lambda,\mathrm{bg}}$ is the intensity incident on it from behind.
If the same components extend into a nearby region free of the cloud, the intensity there is $I_{\lambda,\mathrm{fg}}+I_{\lambda,\mathrm{bg}}$.
Scattered light detected in some dense cores at 3.6 and 4.5\,\micron\ \citep{Steinacker2015} can partially fill in the absorption. Neglecting this contribution in Equation~(\ref{eq:transfer}) leads to an underestimate of $\tau_\lambda$ even when $I_{\lambda,\mathrm{fg}}$ and $I_{\lambda,\mathrm{bg}}$ are known.

An opaque core provides a way to estimate the foreground. In their method~A, \citet{Ragan2009} adopted the 8\,\micron\ intensity at the dust opacity peak. \citet{Butler2012} tested for saturation by requiring consistent minimum intensities in spatially independent regions, an approach extended to the far infrared by \citet{LimTan2014}. The atlas alone cannot separate the foreground from the light behind a particular cloud.

For a fixed foreground estimate, the optical depth inferred from a reference intensity $I_{\lambda,\mathrm{off}}$ is
\begin{equation}
 \tau_\lambda = \ln\left(\frac{I_{\lambda,\mathrm{off}}-I_{\lambda,\mathrm{fg}}}
 {I_\lambda-I_{\lambda,\mathrm{fg}}}\right).
 \label{eq:tau}
\end{equation}
For a given foreground, the difference in optical depth obtained with two off-cloud references is simply the logarithm of the ratio of their foreground-subtracted intensities. Thus, even a small change in the adopted reference can have a large effect on $\tau_\lambda$ when the foreground accounts for much of the off-cloud intensity. Both foreground-subtracted intensities in Equation~(\ref{eq:tau}) must be positive.

This dependence is particularly important for dark lanes that occupy much of the LMF window \citep{Butler2009}. For a Gaussian optical-depth profile with a central value of unity and a FWHM of 14\arcmin, the median local response to the absorption is 0.75 in the observed fields and 0.90 in the simulations (Figure~\ref{fig:inject}a). In this case, the background estimate follows much of the decrement, and using it as the off-cloud intensity would underestimate the optical depth. A practical test is to select reference fields on opposite sides of the lane at similar Galactic latitude and compare the extinction spectra inferred from the two references.

\subsection{Measuring nebular emission against the Galactic background}
The same dependence on angular size affects measurements of extended emission. For Gaussian emission with a peak equal to the tile median background and a FWHM of 14\arcmin, the median local response of \texttt{BACKGROUND} is 0.86 in the observed fields and 0.76 in the simulations (Figure~\ref{fig:inject}a). These ratios apply within the half-maximum contour and cannot be used to correct integrated fluxes. If we measured fluxes directly from \texttt{RESIDUAL}, we could therefore remove a larger fraction of the emission from a nearby, well-resolved nebula than from a more distant one of the same physical size.

\citet{Murgia2026} separated the 3.3\,\micron\ PAH feature and Br$\alpha$ from the underlying continuum in SPHEREx spectra. Toward an \ion{H}{2} region, we also need to distinguish the emission associated with the nebula from that arising elsewhere along the line of sight. Two fields outside the nebula with similar continua may differ appreciably in either feature. Using the atlas to select such fields, one could subtract each reference spectrum in turn from the nebular \texttt{SCIENCE} spectrum and repeat the continuum fit. The resulting range in the PAH-to-Br$\alpha$ ratio would measure its sensitivity to the choice of reference. For each region, this comparison requires common valid pixels in the feature and continuum channels and integration of the spectral model over each channel response.

\subsection{Application to Roman fields}
The overlap with the Roman survey offers a way to study how the limiting magnitude varies with Galactic surface brightness at a given stellar density. For this purpose, one could compare artificial-star recovery rates among fields of similar crowding but different background intensities. Since the simulated bias increases with source density (Figure~\ref{fig:inject}c), such a test would require comparing the atlas estimates with local sky measurements in the Roman images.

Most of the \href{https://roman-docs.stsci.edu/roman-community-defined-surveys/galactic-plane-survey}{Roman wide-field survey} uses F129, F158, F184, and F213 \citep{RGPS2025}. For the adopted reference strips, F129 and F213 bracket the survey-wide contrast reversal (Figure~\ref{fig:contrast}), whereas the bulge reversal near 2\,\micron\ falls within F213.

For a Wide Field Instrument (WFI) comparison, the SPHEREx $I_\nu$ in each region can be averaged with weights proportional to $A_{\rm eff}(\lambda)\,d\lambda/\lambda$ using the \href{https://roman-docs.stsci.edu/roman-instruments/the-wide-field-instrument/observing-with-the-wfi/wfi-optical-elements}{WFI effective area} before the ratio is formed. The angular resolution and treatment of resolved stars should be matched. F106 observations of Serpens South require screening of channels 16--17 (Section~\ref{sec:hei}). The atlas excludes zodiacal light and cannot predict the total WFI sky level on its own.

\section{Summary} \label{sec:summary}
We have extended the measurement of the local infrared background from a single SPHEREx pilot field to the 691\,deg$^2$ wide-field footprint of the RGPS. In 339 spectral cubes and 100 single-channel mosaics, we provide the observed intensities and the corresponding background estimates from 0.75 to 5\,\micron\ on a common Galactic grid. By retaining the 14\arcmin\ window of the pilot study and replacing the mode-based cutoff with symmetric clipping, we reduced the fraction of large jumps between adjacent filter nodes by 97.9\% relative to our earlier DR1 reduction (Section~\ref{sec:steps}).

For the survey as a whole, we find that the Galactic midplane becomes brighter than the reference strips near 1.5\,\micron. Toward the bulge, this transition occurs near 2\,\micron. We see the same behavior in the input images. At a given wavelength, moving the reference strips closer to the plane can change the midplane from relatively bright to relatively faint. Thus, the contrast depends on where we measure the background as well as on the wavelength at which we observe.

In simulations, the median background exceeded the known diffuse intensity by 7.3\%. The dependence of this bias on source density limits the use of a single correction across the survey. On scales of $0.7^\circ$, the deficit in the SPHEREx input intensity relative to DIRBE correlates with bright-star intensity at 1.25 and 2.2\,\micron. Although this comparison tests the input photometry on large scales, it does not establish the absolute level of the background on arcminute scales.

For an individual cloud or nebula, the angular extent of the source helps determine where to measure the background. For Gaussian emission peaking at the tile median background, the median local response within the half-maximum contour reaches 0.5 at interpolated FWHM values of $7.7\arcmin$ in observed fields and $8.8\arcmin$ in simulations. Thus, even for sources narrower than the filter window, the local background estimate can include much of the emission near the source center.

A nearby field that matches the background in one band may differ appreciably in another. With the atlas, we can compare the \texttt{SCIENCE} spectra on opposite sides of a cloud over the available SPHEREx channels. If we use the filtered \texttt{BACKGROUND} spectra instead, the entire filter window at each reference position should lie outside the cloud. By deriving an extinction curve with each reference and the same independent foreground estimate, we can assess which features of the curve persist when we change the reference field.

\vspace{0.6\baselineskip}
\section*{Data availability}
The SPHEREx DR1 input cubes are available from IRSA \citep{SPHEREx_DR1_cube}.
CaltechDATA has reserved a DOI for atlas v1.0.0 \citep{LimAtlas2026}. The README describes the products, and \texttt{MANIFEST.csv} lists checksums for the 48 ZIP archives and 439 FITS files. Requests for access to the data and analysis code during review may be directed to the corresponding author.

\begin{acknowledgments}
This publication makes use of data products from the Spectro-Photometer for the History of the Universe, Epoch of
Reionization and Ices Explorer (SPHEREx), which is a joint project of the Jet Propulsion Laboratory and the California
Institute of Technology, and is funded by the National Aeronautics and Space Administration.
This research has made use of the NASA/IPAC Infrared Science Archive, which is funded by the National Aeronautics and
Space Administration and operated by the California Institute of Technology.
This publication makes use of data products from the Two Micron All Sky Survey, which is a joint project of the
University of Massachusetts and the Infrared Processing and Analysis Center/California Institute of Technology, funded
by the National Aeronautics and Space Administration and the National Science Foundation.
We acknowledge the use of the Legacy Archive for Microwave Background Data Analysis (LAMBDA), part of the High Energy
Astrophysics Science Archive Center (HEASARC). HEASARC/LAMBDA is a service of the Astrophysics Science Division at the
NASA Goddard Space Flight Center.

The authors used OpenAI Codex and Anthropic Claude to develop analysis software and to draft and revise portions of the manuscript. The authors take responsibility for the analysis and the text.
\end{acknowledgments}

\facilities{SPHEREx, IRSA, COBE(DIRBE), CTIO:2MASS, FLWO:2MASS}
\software{Astropy \citep{Astropy2013,Astropy2018,Astropy2022}, NumPy \citep{Harris2020}, SciPy \citep{Virtanen2020}, Matplotlib \citep{Hunter2007}, reproject v0.14.0 \citep{reproject}}

\appendix
\section{Injection--recovery tiles} \label{app:inject}
Table~\ref{tab:inject} gives the simulated level bias for each field in Figure~\ref{fig:inject}c.
\begin{table*}[!htbp]
\centering
\caption{Injection--recovery tiles and level biases (Section~\ref{sec:inject}) \label{tab:inject}}
\footnotesize
\setlength{\tabcolsep}{3pt}
\renewcommand{\arraystretch}{0.93}
\begin{tabular}{lccccc}
\hline
{Tile} & {$\ell_c$} & {$b_c$} & {Source density} & {Level bias} & {Range} \\
 & {(deg)} & {(deg)} & {(px$^{-1}$)} & {median (\%)} & {(\%)} \\
\hline

\texttt{g+0000\_+0000} & 359.1 & $+0.9$ & 0.019 & 4.0 & 1.5--4.7 \\
\texttt{g-0001\_-0001} & 0.9 & $-0.9$ & 0.019 & 4.5 & 1.5--6.4 \\
\texttt{g-0007\_+0000} & 11.7 & $+0.9$ & 0.026 & 7.6 & 5.4--9.4 \\
\texttt{g-0012\_+0000} & 20.8 & $+0.9$ & 0.027 & 7.7 & 4.7--8.6 \\
\texttt{g-0016\_+0002} & 28.0 & $+4.5$ & 0.028 & 8.1 & 2.6--13.1 \\
\texttt{g+0020\_+0000} & 323.0 & $+0.9$ & 0.027 & 8.1 & 6.0--11.0 \\
\texttt{g+0028\_+0001} & 308.5 & $+2.7$ & 0.029 & 10.1 & 6.9--15.0 \\
\texttt{g+0037\_+0000} & 292.3 & $+0.9$ & 0.027 & 10.4 & 6.6--13.9 \\
\hline
\end{tabular}

\par\smallskip\begin{minipage}{0.96\textwidth}\footnotesize Channels 1, 18, 35, 54, 84 and 102 (0.753, 1.113, 1.656, 2.575, 4.368 and 4.988\,\micron; one per
detector) in every tile. Two tile centers (\texttt{g-0016\_+0002}, \texttt{g+0028\_+0001}) fall outside the footprint. For Gaussian emission, 47/48 pairs contribute at 2--20\arcmin\ (no central samples in channel 35 of \texttt{g-0001\_-0001}) and 48/48 at 40\arcmin. At 2\arcmin, the median is one node per pair. Source density is the median over channels of $>5\sigma$ residual peaks per valid pixel. Level
bias is the median node-level fractional bias of \texttt{BACKGROUND} on simulated fields (known truth); median and
range over the six channels.\end{minipage}
\end{table*}

\bibskip=0pt
\AddToHook{cmd/bibitem/before}{\baselineskip=12.5pt\relax\parskip=0pt\relax}
\bibliography{refs}{}
\bibliographystyle{aasjournalv7}

\end{document}